\documentclass[a4paper,11pt]{article}

\usepackage{pos}
\usepackage{wrapfig}
\usepackage{gensymb}
\usepackage{soul}
\usepackage[capitalize]{cleveref}
\usepackage{lineno}
\usepackage{comment}

\usepackage{wrapfig}

\usepackage{subcaption}

\usepackage{tikz}
\newlength{\panelwidth}
\newlength{\panelstep}

\usepackage{titlesec}

\titlespacing{\section}
  {0pt}{2ex plus .5ex minus .2ex}{0.5ex plus .1ex}

\titlespacing{\subsection}
  {0pt}{2ex plus .5ex minus .2ex}{0.5ex plus .1ex}
\title{Measuring the Lateral Distribution of Muons in Air
Showers with IceTop}
\ShortTitle{IceTop Muon LDF}

\author*[a]{Lincoln Draper}
\author[a]{Dennis Soldin}
\onbehalf[1]{for the IceCube Collaboration}

\affiliation[a]{Department of Physics and Astronomy, University of Utah,\\
Salt Lake City UT, 84116, USA}

\emailAdd{lincoln.draper@utah.edu}

\abstract{The surface detector of the IceCube Neutrino Observatory, IceTop, measures electromagnetic particles and GeV muons from cosmic ray initiated air showers in the PeV to EeV energy range. Those surface measurements are complemented by the measurement of TeV muons by the deep in-ice detector. Using a novel event reconstruction method we are able to simultaneously reconstruct the lateral distribution function (LDF) of both, electromagnetic particles and muons on a shower-by-shower basis. In this proceeding, we report on the development of a pipeline for measuring the muon LDF for events recorded by IceTop. The muon LDF shape is compared to predictions from SIBYLL2.1, EPOS-LHC, and QGSJET-II-04.}

\FullConference{International Symposium on Very High Energy Cosmic Ray Interactions (ISVHECRI2026)\\
5-10 July, 2026\\
Lecce, Italy\\}

\begin{document}

\maketitle


\section{Introduction}

Muons produced in cosmic-ray initiated extensive air showers (EASs) result primarily from hadronic interactions throughout the particle cascade. Those muons are useful observables for cosmic-ray composition measurements, as well as for probing hadronic interactions in a phase space inaccessible to current accelerators~\cite{Albrecht:2025kbb}. Unfortunately, large systematic uncertainties are associated with EAS muon measurements due to observed discrepancies between simulated and measured muon observables~\cite{Albrecht:2021cxw}. A meta-analysis of data from nine air-shower experiments found a deficit in the simulated muon number when compared to measurements that increases with energy~\cite{Dembinski:2019uta,Soldin:2021wyv,Cazon:2020zhx}, commonly referred to as the \textit{Muon Puzzle}. Several other muon observables have been reported to show disagreement between measurements and simulations, including some discrepancies in the evolution of muon content with the zenith angle of the incoming cosmic rays~\cite{KASCADE-Grande:2017wfe, 2022icrc.confE.372R, Aartsen_2016, Soldin:2018vak}.

\begin{figure}[b]
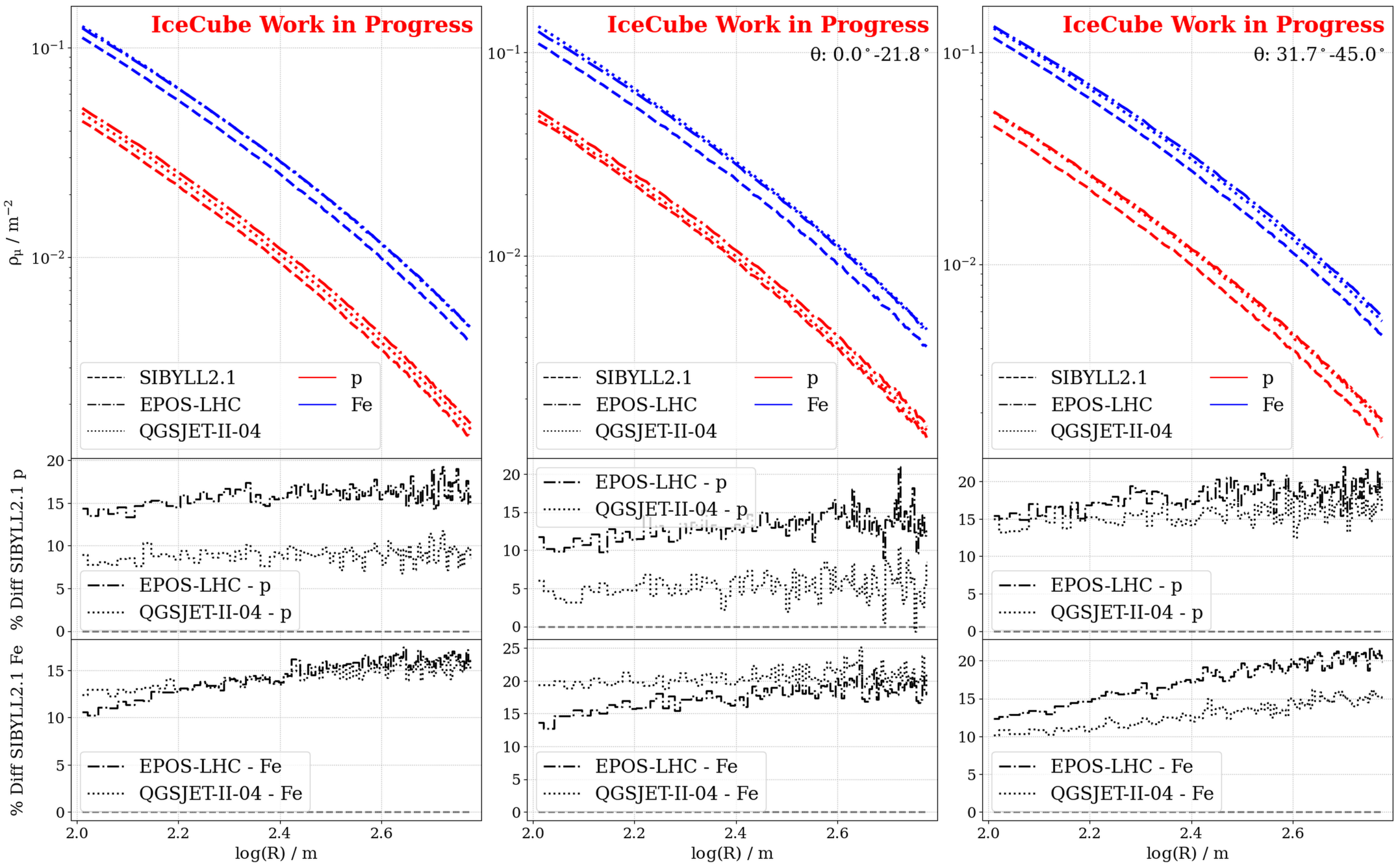

  \centering
  \setlength{\panelwidth}{0.33\linewidth}
  \setlength{\panelstep}{\panelwidth}
  \addtolength{\panelstep}{-0.35cm}

  \begin{tikzpicture}[x=\panelstep, y=1cm]
    \node[anchor=south west, inner sep=0, outer sep=0] (p3) at (2,0)
      {\includegraphics[width=\panelwidth]
        {isvhecri_proc/Post_anal_Z0.79_avg_mod_ldf_10x.jpeg}};
    \node[anchor=north, yshift=-2pt, font=\small] at (p3.south) {(c)};

    \node[anchor=south west, inner sep=0, outer sep=0] (p2) at (1,0)
      {\includegraphics[width=\panelwidth]
        {isvhecri_proc/Post_anal_Z0.38_avg_mod_ldf_10x.jpeg}};
    \node[anchor=north, yshift=-2pt, font=\small] at (p2.south) {(b)};

    \node[anchor=south west, inner sep=0, outer sep=0] (p1) at (0,0)
      {\includegraphics[width=\panelwidth]
        {isvhecri_proc/Post_anal_avg_mod_ldf_10x.jpeg}};
    \node[anchor=north, yshift=-2pt, font=\small] at (p1.south) {(a)};
  \end{tikzpicture}

\vspace{-.5em}
  \caption{The muon LDF from 100 m - 600 m as predicted from CORSIKA~\cite{Heck:1998vt} simulations made using the hadronic interaction models SIBYLL2.1, QGSJET-II-04, and EPOS-LHC for the energy range 100 TeV to 100 PeV and zenith angles up to 45$^\circ$. Panel (a) shows the LDF averaged over all energies and zenith angles. (b) and (c) show the LDF averaged over the whole energy range in the zenith bins 0$^\circ$-21.8$^\circ$ and 31.7$^\circ$-45$^\circ$. The subpanel for each figure shows the percent difference between the indicated model and SIBYLL2.1 for proton and iron primaries separately.}
  \label{fig:LDF_sim_pred}

  \phantomsubcaption\label{fig:LDF-a}
  \phantomsubcaption\label{fig:LDF-b}
  \phantomsubcaption\label{fig:LDF-c}
  
\end{figure}

Muons are tracers of the hadronic interactions in EASs because they originate from decays of hadrons, in particular, pion and kaon decays. Hadronic interaction models must extrapolate our knowledge of particle physics to high-energy interactions in the forward region, which are not constrained by accelerator data and cannot be described by perturbative quantum chromodynamics~\cite{Albrecht:2025kbb,Albrecht:2021cxw}. These phenomenological models have large differences in their predictions for muon observables. Therefore, the measurement of the muon content of EASs can provide strong constraints on hadronic interaction models.

One observable of interest is the lateral distribution function (LDF) of muons in EASs which describes the muon density at observation level as a function of the radial distance from the shower axis. In what follows we consider the commonly used hadronic interaction models SIBYLL2.1~\cite{Ahn:2009wx}, QGSJET-II-04~\cite{Ostapchenko:2005nj,Ostapchenko:2013pia, Ostapchenko:2010vb}, and EPOS-LHC~\cite{Pierog:2013ria,Pierog:2015ifw}. \Cref{fig:LDF_sim_pred} shows the spread in model predictions for the muon lateral distribution. \cref{fig:LDF-a} shows the average model prediction over the energy range of about 100 TeV to 100 PeV for proton and iron primaries and zenith angles up to 45$^\circ$. The muon LDF for protons across all three models is clearly distinguishable by their normalization, but the EPOS-LHC and QGSJET-II-04 muon LDFs for iron overlap over almost the full radial range considered. \cref{fig:LDF-b} and \cref{fig:LDF-c} show the energy averaged LDFs in a vertical (0$^\circ$-21.8$^\circ$) and inclined (31.7$^\circ$-45.0$^\circ$) zenith bin. One can see a difference in the zenith dependence for the normalization of the proton showers and the slope of the muon LDF for iron showers across models. The LDFs can be further binned by energy and other model dependent trends are observed. Inspecting the LDFs in different bins of energy, zenith, or a combination of both allows one to differentiate between hadronic interaction models to a much greater degree than simply considering an average LDF across all parameters as depicted in \cref{fig:LDF-a}. 

We use data from the IceCube Neutrino Observatory, specifically its surface array IceTop, to create and verify an analysis pipeline for measuring the muon LDF. We report a preliminary measurement of the muon LDF recorded by IceTop and compare it to predictions from SIBYLL2.1, QGSJET-II-04, and EPOS-LHC.

\section{The IceCube Neutrino Observatory}

The IceCube Neutrino Observatory is a cubic kilometer volume detector located at the geographic South Pole~\cite{Aartsen:2016nxy}. It consists of more than 5,100 digital optical modules (DOMs) buried roughly 1.5 to 2.5 kilometers deep in the Antarctic ice. Due to the large overburden, the in-ice detector is sensitive to EAS muons with energy of a few hundred GeV or greater. 

IceCube is complemented by the surface array IceTop which consists of 81 detector stations spaced approximately 125 m apart on a triangular grid~\cite{IceCube:2012nn}. Each detector station is comprised of two ice-Cherenkov tanks and each tank is equipped with one high-gain DOM and one low-gain DOM. All signals are calibrated in units of vertical equivalent muons (VEM) which corresponds to the average energy deposition in an IceTop tank from a through going muon with zenith angle near vertical. If both tanks record a signal within a 1 $\mu$s coincidence window the signals are saved as a hard local coincidence (HLC). If only one tank records a signal then the signal of the station is saved as a soft local coincidence (SLC). The signals are stored as a time stamp and integrated charge over the DOM's readout window. SLCs are of great use for detecting muons as they have a much higher purity of muon signals relative to HLCs, especially at large distances from the shower axis. This is due to the fact that, relative to muons, the electromagnetic particle population is much denser closer to the core and then falls off more quickly with increasing distance from the shower axis~\cite{IceCube:2021ixw}. Previous IceTop muon analyses have used the distribution of SLC signals in IceTop as a means of estimating the aggregate EAS muon density detected by IceTop~\cite{IceCubeCollaboration:2022tla}.

\section{Event Reconstruction}

The traditional IceTop reconstruction fits a single lateral distribution function to only the HLC signals belonging to the event~\cite{IceCube:2012nn}. In the traditional reconstruction, the reconstructed signal strength at 125 m, $S_{125}$, is used as a proxy for the cosmic ray energy. In order to measure the muon LDF, a novel two-component LDF event reconstruction is employed. In this two-component approach, an electromagnetic and a muonic LDF are simultaneously fit to both HLC and SLC signals in a multi-step likelihood minimization procedure~\cite{weyrauch2025muonnumberreconstructionicetop}. The electromagnetic LDF is the double logarithmic parabola function used in the standard IceTop reconstruction. The functional form is
\begin{equation}\label{eq:em_ldf}
    S_\text{em}(r) = S_\text{em,125}\cdot\left(\frac{r}{125\text{ m}}\right)^{-\beta_{\text{em}}-\kappa(S_{125})\log_{10}(r/125\text{ m})}\,,
\end{equation}
where the reconstructed electromagnetic signal strength at 125 m from the shower core, $S_\text{em,125}$, is used as an energy proxy as is standard for cosmic-ray surface detectors. $\beta_{\text{em}}$ is a free parameter that describes the slope of the EM LDF, i.e. how quickly the density of electromagnetic particles decreases with distance $r$ from the shower axis, and $\kappa$ is fixed during the reconstruction as a function of $S_\text{em,125}$.

The muon LDF is a modified Greisen function~\cite{Greisen:1960wc}. The functional form is 
\begin{equation}\label{eq:mu_ldf}
    S_\mu(r) = S_{\mu,550}\left(\frac{r}{550\text{ m}}\right)^{-\beta_\mu(S_\text{125})}\left(\frac{r+R_{\mathrm{Mol}}(\theta)}{550\text{ m}+R_{\mathrm{Mol}}(\theta)}\right)^{-\gamma}\,,
\end{equation}
\begin{wrapfigure}{r}{0.55\linewidth}
    \vspace{-2.5em}
    \begin{center}
    \includegraphics[width=0.55\textwidth]{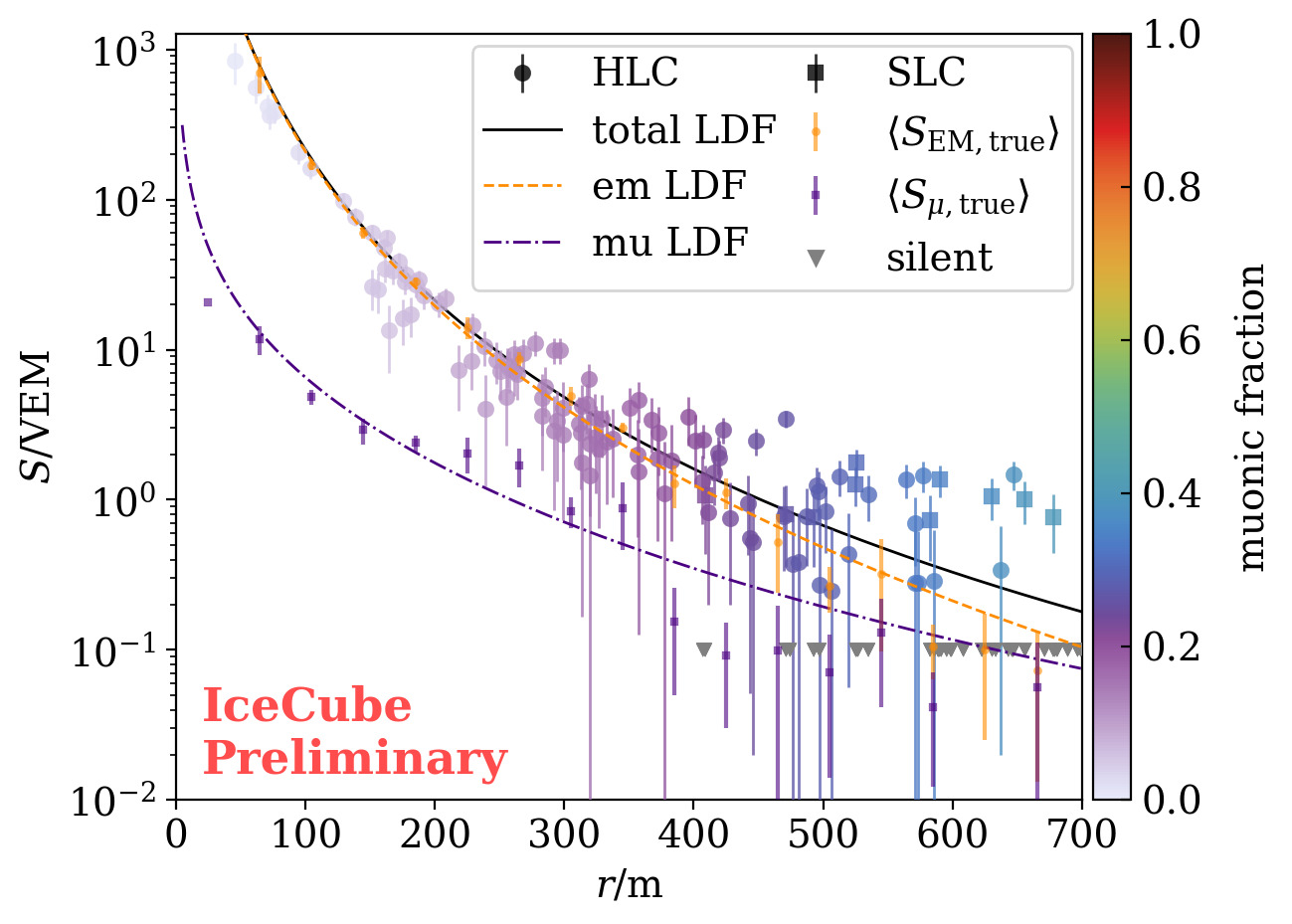}
  \end{center}
  \vspace{-1.5em}
  \caption{An example of the two LDF reconstruction for a simulated proton event at $\log(E / \mathrm{GeV})=7.92$ and 8.51$^\circ$ zenith. Taken from Ref.~\cite{draper2025investigationelectromagneticmuonicairshower}.}
  \label{fig:sim_reco}
\end{wrapfigure}
where, analogously to the electromagnetic LDF, the reconstructed muon signal strength at 550 m, $S_{\mu,550}$, is a proxy for the muon number in IceTop~\cite{weyrauch2025muonnumberreconstructionicetop}. The total LDF for the event is the sum of the electromagnetic and muon components. Hence, the total size of an individual air shower is represented by the combination of the separate normalizations $S_\text{em,125}$ and $S_{\mu,550}$. Here, $\beta_\mu$ is fixed as a function $S_\text{em,125}$ during the reconstruction and $\gamma$ is a free parameter that describes the shape of the muon LDF. $R_{\mathrm{Mol}}$ is the muon Moli$\Grave{\mathrm{e}}$re radius as defined by Greisen. At sea level, for vertical air showers, it corresponds to about 320 m~\cite{Greisen:1960wc}. Here, it is parametrized as a function of zenith and corresponds to the distance at which $50\%$ of muons are contained in an EAS. The muon Moli$\Grave{\mathrm{e}}$re radius was found to follow a power law in simulations, regardless of hadronic interaction model, and is thus parametrized as $C+ab^\theta$ where C, a, and b are constants that are found by fitting to the muon Moli$\Grave{\mathrm{e}}$re radius averaged across the three hadronic interaction models used in this work.

The two-component LDF reconstruction applied to a simulated proton event at $\log(E / \mathrm{GeV})=7.92$ and 8.51$^\circ$ zenith angle is shown in \cref{fig:sim_reco}. The plot shows the signal strength in an IceTop tank as a function of the radial distance from the shower axis. The colored dots correspond to the simulated signal deposit in each tank. The symbols are circles for HLCs, squares for SLCs, and triangles for tanks without a signal. The black line shows the total LDF fit to the signals which is a sum of the muon LDF (purple line) and electromagnetic LDF (orange line). The color assigned to each IceTop tank is the reconstructed muon fraction at each distance, which is the ratio of the muon LDF to electromagnetic LDF at a given distance. For comparison, the true signal deposit from muons and electromagnetic particles is shown as the small purple and orange circles, respectively. It can be seen that the two separate LDFs trace their respective true component signal pulses. Additional technical details of the reconstruction and performance verification may be found in Refs.~\cite{Weyrauch:2025hyw,IceCube:2023suf,weyrauch2025muonnumberreconstructionicetop,draper2025investigationelectromagneticmuonicairshower}.

\section{Dataset}\label{sec:cuts}

The simulation set for this analysis consists of CORSIKA~\cite{Heck:1998vt} v73700 simulations for p, He, O, and Fe generated using the high-energy hadronic interaction models SIBYLL2.1, QGSJET-II-04, and EPOS-LHC. For each model and primary 20,000 showers are generated and each shower is resampled 100 times. The simulations use FLUKA 2011.2c~\cite{Battistoni:2007zzb} for low-energy interactions and utilize the snow height above IceTop tanks during the 2012 season for detector simulation. The simulations cover the energy range of $10^5$ to $10^8$ GeV and a zenith range up to 65$^\circ$. Each dataset is weighted according to the H4a flux model~\cite{Gaisser:2011klf}. The IceTop measurements against which the models are compared consist of $\sim$1$\%$ of the 2012 IceTop dataset, corresponding to about 4.1 days of detector livetime. This dataset is intended as a verification of the analysis pipeline, not as a complete, stand-alone measurement of the muon LDF.

\begin{wrapfigure}{r}{0.55\linewidth}
    \begin{center}
    \vspace{-1em}
    \includegraphics[width=0.55\textwidth]{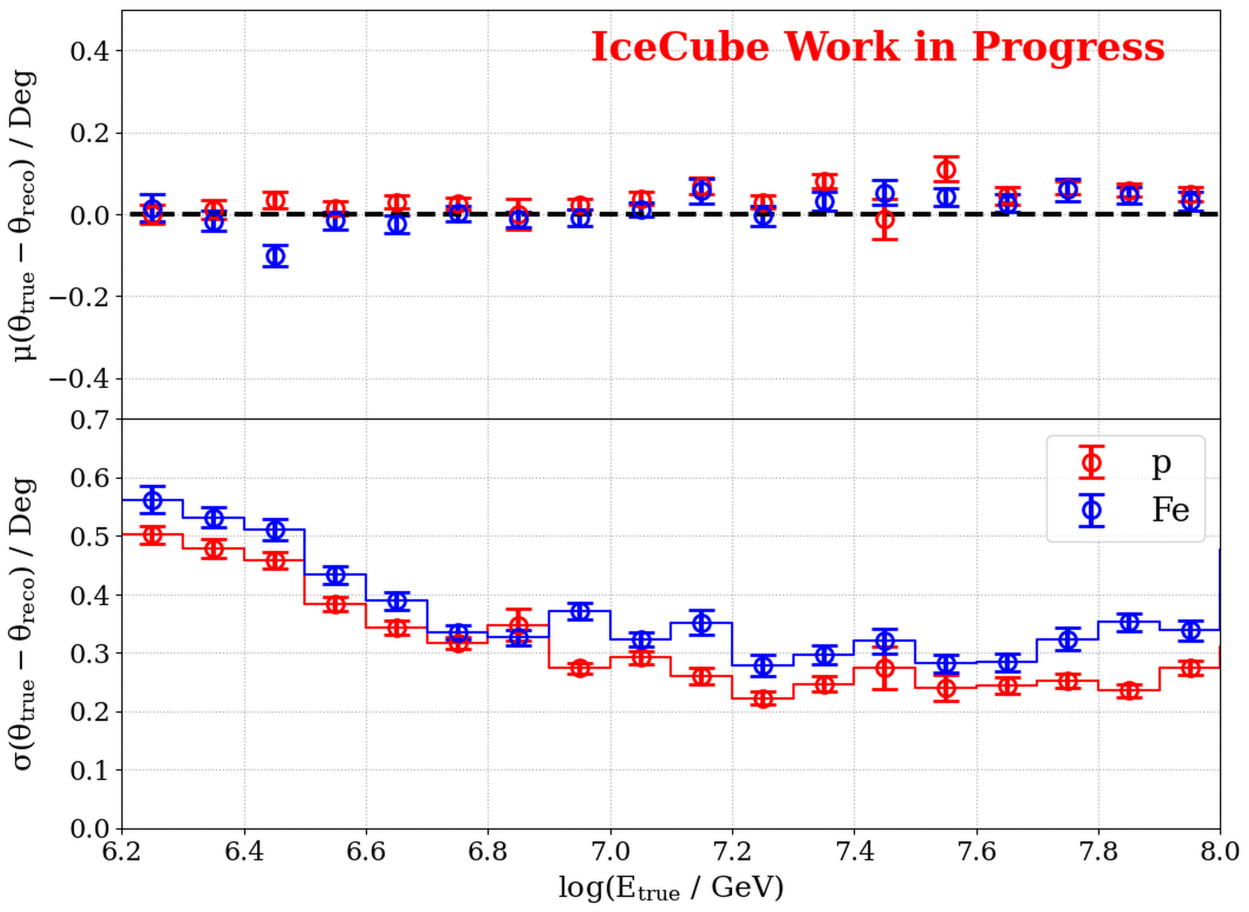}
  \end{center}
  \vspace{-1.em}
  \caption{Upper: The bias ($\mu$) of the zenith angle reconstruction. Lower: The resolution ($\sigma$) of the zenith angle reconstruction. The bias and resolution are the mean and one standard deviation spread of the true minus reconstructed value in each energy bin, respectively. In both plots proton (red) and iron (blue) are shown separately.}
  \label{fig:ang_rec}
\end{wrapfigure}

Both simulated and data events must pass a set of quality cuts in order to be used for the following analysis. We first apply a set of cuts optimized for energy reconstruction in IceTop~\cite{pyras2025advancesreconstructingcosmicrayenergy} as well as a cut of primary energy $E_0\gtrsim$2.5 PeV as has been done in previous IceTop analyses~\cite{IceCubeCollaboration:2022tla}. We then apply a set of cuts optimized specifically for muon LDF reconstruction. A time cleaning of SLC pulses is applied to all events after which at least 6 SLC pulses must still remain in the event. We then require $\beta_{\mathrm{em}}<4.4$ and $\log(S_{\mu,550})>-2.6$ to remove mis-reconstructed events. In what follows the muon LDF is considered in three different zenith bins: $[0^\circ,21.8^\circ)$, $[21.8^\circ,31.7^\circ)$, and $[31.7^\circ,45.0^\circ]$. These bins were chosen based on an earlier study of the muon LDF in EASs~\cite{2022icrc.confE.372R}.

\section{Results}

Using the two-component reconstruction, we obtain energy and angular resolutions comparable to those of previous IceTop analyses~\cite{IceCube:2013ftu}. The energy resolution is better than 0.1 in $\log(E_0)$ above 2.5 PeV~\cite{weyrauch2025muonnumberreconstructionicetop} and the zenith angle reconstruction performance is shown in \cref{fig:ang_rec}. The angular reconstruction shows a stable bias near 0$^\circ$ and a resolution below 0.4$^\circ$ above 10 PeV. For the simulation predictions shown below no accidental SLC background hits have been included in the simulated events.

\begin{figure}[!tb]
    \centering
    \includegraphics[width=0.95\linewidth]{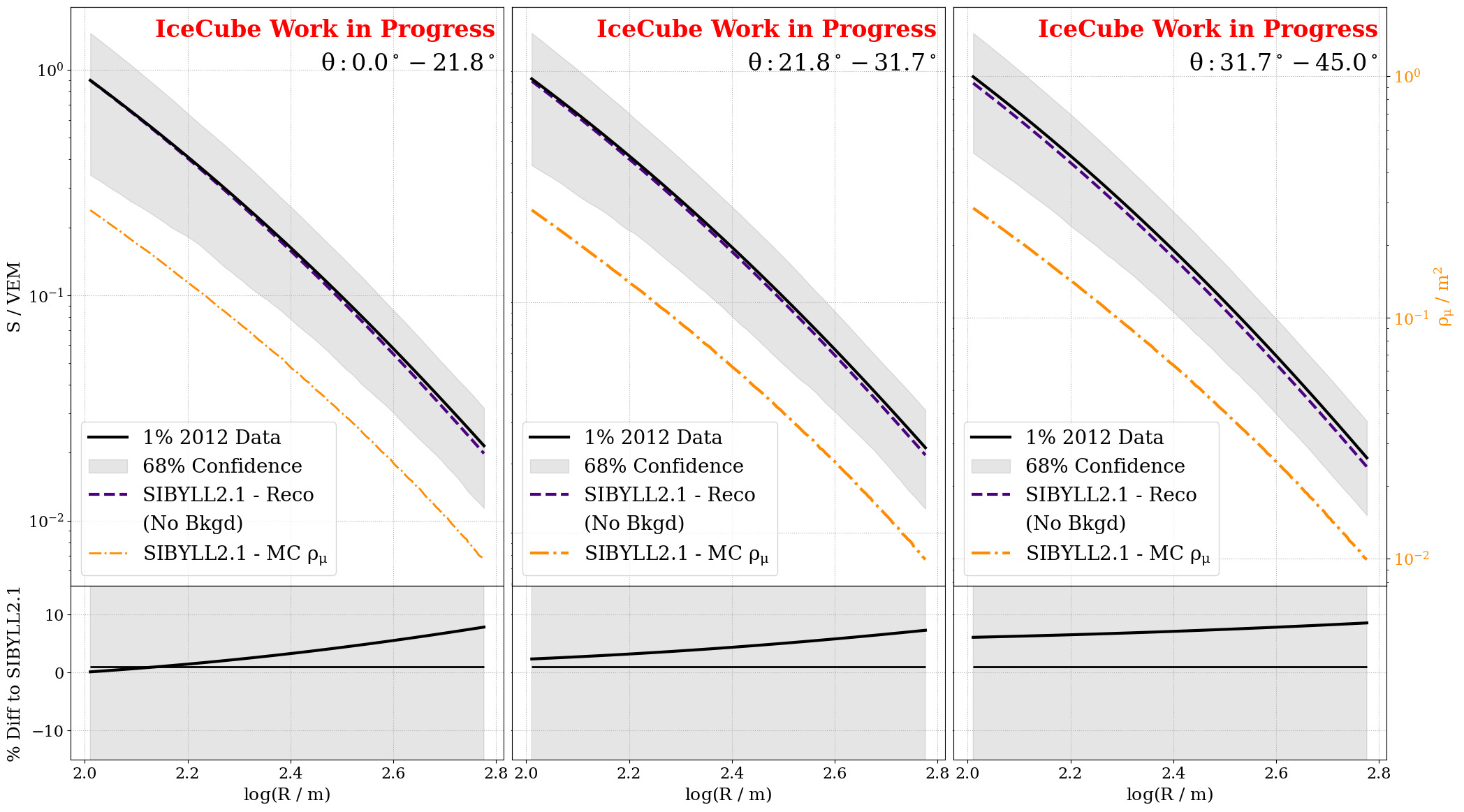}
    \caption{The average LDF found in three different zenith bins as labelled in the top right of the figure. A comparison is made between the H4a weighted SIBYLL2.1 prediction and 1$\%$ of IceTop 2012 data in the energy range $2.5\text{ PeV}\lesssim E_0\lesssim100$ PeV. The raw muon LDF (orange line) is included only as a shape reference. The gray band denotes statistical uncertainties only. The subplot shows the percent difference between the SIBYLL2.1 simulation reconstruction and data.}
    \label{fig:sibyll_comp}
\end{figure}

In order to obtain the average muon LDF in each zenith bin we reconstruct every event using the two-component LDF method. The parameters from all events that pass the quality cuts, described in \cref{sec:cuts}, are then averaged and used to plot the lateral distribution function defined in \cref{eq:mu_ldf}. In \cref{fig:sibyll_comp}, the reconstructed LDF averaged over the energy range $2.5\text{ PeV}\lesssim E_0\lesssim100$ PeV from data and simulation are plotted together for three separate zenith bins for SIBYLL2.1. The raw muon LDF from CORSIKA, i.e. the density of muons at ground in the shower independent of the detector, is also drawn as the orange line as a shape comparison for the reconstructed LDF. The relationship between the data and prediction from SIBYLL2.1 varies with zenith angle although the large statistical uncertainties prevent drawing any conclusions from these plots. Future work with a larger sample size will reduce the statistical uncertainties. Interestingly, KASCADE-Grande observed an increasing discrepancy between SIBYLL2.1 predictions for the muon LDF relative to their data in earlier work~\cite{2022icrc.confE.372R}.

\begin{figure}[!tb]
    \centering
    \mbox{\hspace{-2em}\includegraphics[width=0.92\linewidth]{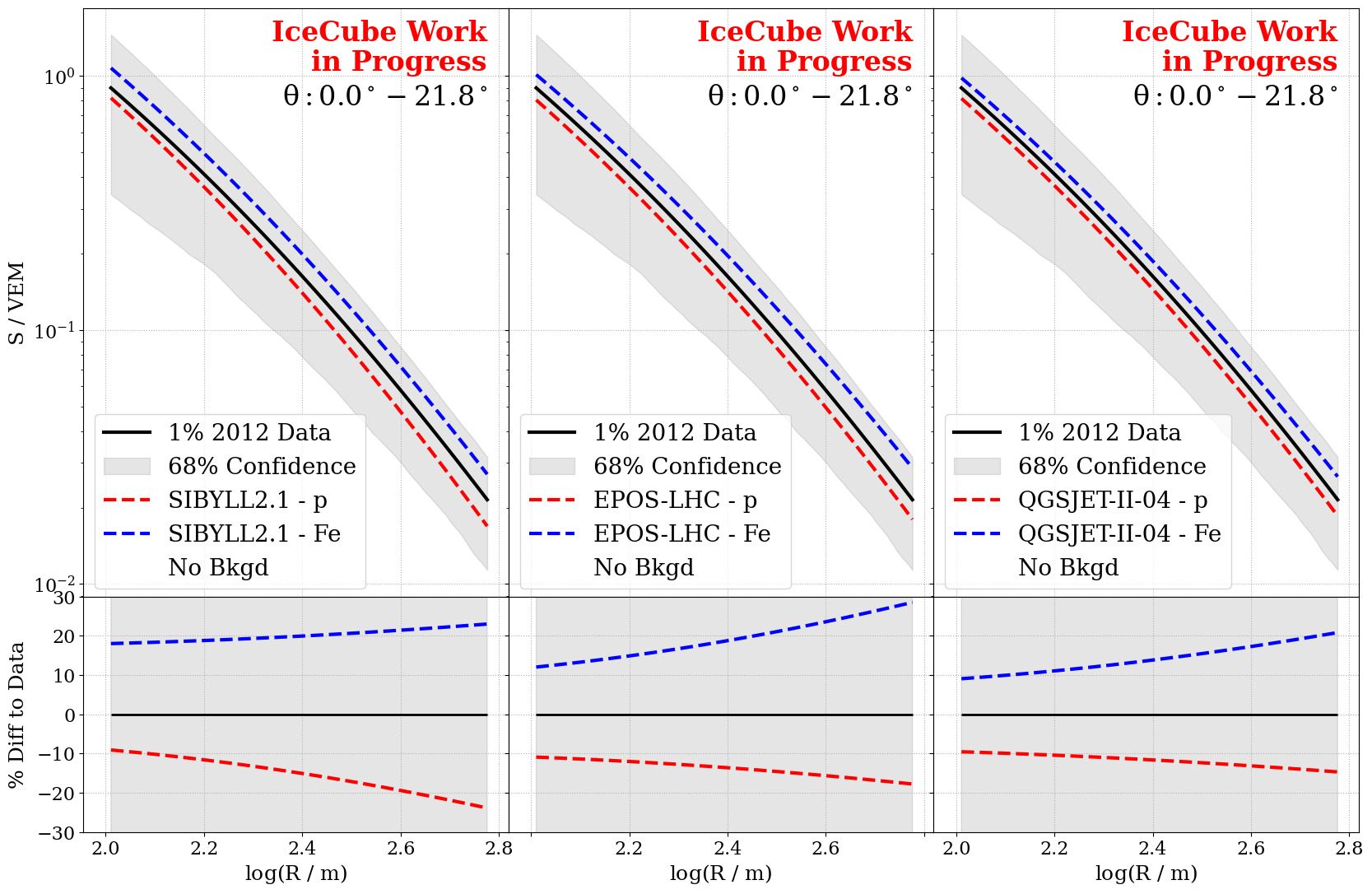}}
    \caption{Average muon LDF predicted by SIBYLL2.1 (left), EPOS-LHC (middle), and QGSJET-II-04 (right) compared to IceTop data. The comparison is made for the energy range $2.5\text{ PeV}\lesssim E_0\lesssim100$ PeV and for zenith angles $<21.8^\circ$. The predictions for proton (red) and iron (blue) are shown separately for each model. The gray band denotes statistical uncertainties only. The subplot shows the percent difference between the model and data.}
    \label{fig:all_comp}
\end{figure}

\cref{fig:all_comp} shows the reconstructed LDF averaged over all energies for each of the three interaction models compared to the data separately for the most vertical zenith bin of 0$^\circ$-21.8$^\circ$. Again, the large uncertainties preclude drawing any conclusions, but a clear difference between model predictions can be seen, predominantly in the percent difference sub-panel. This method may be used as a means of constraining hadronic interaction models, especially with regard to their zenith dependent predictions for muon observables. The differing slopes of the muon LDF for different primaries can also be seen suggesting a possible future use of the steepness of the muon LDF for informing composition measurements.

\section{Conclusions and Outlook}

We presented the verification of an analysis pipeline for the measurement of the muon LDF with the IceTop detector using a novel two-component LDF reconstruction. The preliminary results of the pipeline were compared to simulations of the muon LDF using three different hadronic interaction models, SIBYLL2.1, QGSJET-II-04, and EPOS-LHC. The current statistical uncertainties limit interpretations of the measurement regarding agreement with a specific hadronic interaction model or composition at this point. Nonetheless, these early results indicate a promising future application for this methodological approach.

A complete analysis of the IceTop muon LDF is planned to include multiple years of data enabling finer binning in both zenith and energy which will  reduce the statistical uncertainties inside each bin. We will also leverage the unique construction of IceCube and IceTop to include deep-ice information in conjunction with the surface reconstruction~\cite{IceCube:2023lhg}. This will improve the geometry of coincident events which helps constrain the likelihood space for the overall reconstruction. Furthermore, the measurement of low-energy muons at the surface in coincidence with high-energy muons in the deep ice can provide additional strong constraints on the modeling of hadronic interactions in EASs~\cite{lilly2026}. 

\newpage
\bibliographystyle{ICRC}
\bibliography{bib}

@article{IceCube:2012nn,
    author = "Abbasi, R. and others",
    collaboration = "IceCube",
    title = "{IceTop: The surface component of IceCube}",
    doi = "10.1016/j.nima.2012.10.067",
    journal = "Nucl. Instrum. Meth. A",
    volume = "700",
    pages = "188--220",
    year = "2013"
}

@article{Aartsen:2016nxy,
    author = "Aartsen, M. G. and others",
    collaboration = "IceCube",
    title = "{The IceCube Neutrino Observatory: Instrumentation and Online Systems}",
    doi = "10.1088/1748-0221/12/03/P03012",
    journal = "JINST",
    volume = "12",
    pages = "P03012",
    year = "2017"
}

@article{Gaisser:2011klf,
    author = "Gaisser, T. K.",
    title = "{Spectrum of cosmic-ray nucleons, kaon production, and the atmospheric muon charge ratio}",
    doi = "10.1016/j.astropartphys.2012.02.010",
    journal = "Astropart. Phys.",
    volume = "35",
    pages = "8016",
    year = "2012"
}

@article{Ahn:2009wx,
    author = "Ahn, E.-J. and others",
    title = "{Cosmic ray interaction event generator SIBYLL 2.1}",
    reportNumber = "FERMILAB-PUB-09-304-AE",
    doi = "10.1103/PhysRevD.80.094003",
    journal = "Phys. Rev. D",
    volume = "80",
    pages = "094003",
    year = "2009"
}

@article{Pierog:2013ria,
    author = "Pierog, T. and others",
    title = "{EPOS LHC: Test of collective hadronization with data measured at the CERN Large Hadron Collider}",
    doi = "10.1103/PhysRevC.92.034906",
    journal = "Phys. Rev. C",
    volume = "92",
    pages = "034906",
    year = "2015"
}

@article{Pierog:2015ifw,
    author = "Pierog, T. and Guiot, B. and Werner, K.",
    title = "{Air Shower Development, pion interactions and modified EPOS Model}",
    doi = "10.22323/1.236.0337",
    journal = "PoS",
    volume = "ICRC2015",
    pages = "337",
    year = "2016"
}

@article{Ostapchenko:2013pia,
    author = "Ostapchenko, S.",
    title = "{QGSJET-II: physics, recent improvements, and results for air showers}",
    doi = "10.1051/epjconf/20125202001",
    journal = "EPJ Web Conf.",
    volume = "52",
    pages = "02001",
    year = "2013"
}

@article{Ostapchenko:2005nj,
    author = "Ostapchenko, S.",
    title = "{Nonlinear screening effects in high energy hadronic interactions}",
    doi = "10.1103/PhysRevD.74.014026",
    journal = "Phys. Rev. D",
    volume = "74",
    pages = "014026",
    year = "2006"
}

@article{Ostapchenko:2010vb,
    author = "Ostapchenko, Sergey",
    title = "{Monte Carlo treatment of hadronic interactions in enhanced Pomeron scheme: I. QGSJET-II model}",
    eprint = "1010.1869",
    archivePrefix = "arXiv",
    primaryClass = "hep-ph",
    doi = "10.1103/PhysRevD.83.014018",
    journal = "Phys. Rev. D",
    volume = "83",
    pages = "014018",
    year = "2011"
}

@article{Albrecht:2021cxw,
    author = "Albrecht, J. and others",
    title = "{The Muon Puzzle in cosmic-ray induced air showers and its connection to the Large Hadron Collider}",
    doi = "10.1007/s10509-022-04054-5",
    journal = "Astrophys. Space Sci.",
    volume = "367",
    pages = "27",
    year = "2022"
}

@article{IceCubeCollaboration:2022tla,
    author = "Abbasi, R. and others",
    collaboration = "IceCube",
    title = "{Density of GeV muons in air showers measured with IceTop}",
    doi = "10.1103/PhysRevD.106.032010",
    journal = "Phys. Rev. D",
    volume = "106",
    pages = "032010",
    year = "2022"
}

@article{KASCADE-Grande:2017wfe,
    author = "Apel, W. D. and others",
    collaboration = "KASCADE-Grande",
    title = "{Probing the evolution of the EAS muon content in the atmosphere with KASCADE-Grande}",
    eprint = "1801.05513",
    archivePrefix = "arXiv",
    primaryClass = "astro-ph.HE",
    doi = "10.1016/j.astropartphys.2017.07.001",
    journal = "Astropart. Phys.",
    volume = "95",
    pages = "25--43",
    year = "2017"
}

@article{Dembinski:2019uta,
    author = "Dembinski, H. P. and others",
    collaboration = "EAS-MSU, IceCube, KASCADE-Grande, NEVOD-DECOR, Pierre Auger, SUGAR, Telescope Array, Yakutsk EAS Array",
    title = "{Report on Tests and Measurements of Hadronic Interaction Properties with Air Showers}",
    doi = "10.1051/epjconf/201921002004",
    journal = "EPJ Web Conf.",
    volume = "210",
    pages = "02004",
    year = "2019"
}

@article{Soldin:2021wyv,
    author = "Soldin, Dennis and others",
    collaboration = "EAS-MSU, IceCube, KASCADE-Grande, NEVOD-DECOR, Pierre Auger, SUGAR, Telescope Array, Yakutsk EAS Array",
    title = "{Update on the Combined Analysis of Muon Measurements from Nine Air Shower Experiments}",
    eprint = "2108.08341",
    archivePrefix = "arXiv",
    primaryClass = "astro-ph.HE",
    reportNumber = "PoS-ICRC2021-349",
    doi = "10.22323/1.395.0349",
    journal = "PoS",
    volume = "ICRC2021",
    pages = "349",
    year = "2021"
}

@article{Cazon:2020zhx,
    author = "Cazon, Lorenzo and others",
    collaboration = "EAS-MSU, IceCube, KASCADE-Grande, NEVOD-DECOR, Pierre Auger, SUGAR, Telescope Array, Yakutsk EAS Array",
    title = "{Working Group Report on the Combined Analysis of Muon Density Measurements from Eight Air Shower Experiments}",
    eprint = "2001.07508",
    archivePrefix = "arXiv",
    primaryClass = "astro-ph.HE",
    doi = "10.22323/1.358.0214",
    journal = "PoS",
    volume = "ICRC2019",
    pages = "214",
    year = "2020"
}

@article{IceCube:2023lhg,
    author = "Leszczynska, A. and others",
    collaboration = "IceCube",
    title = "{A multi-detector EAS reconstruction framework for IceCube}",
    doi = "10.22323/1.444.0366",
    journal = "PoS",
    volume = "ICRC2023",
    pages = "366",
    year = "2023"
}

@article{IceCube:2023suf,
    author = "Weyrauch, M. and Soldin, D. and others",
    collaboration = "IceCube",
    title = "{A Two-Component Lateral Distribution Function for the Reconstruction of Air-Shower Events in IceTop}",
    doi = "10.22323/1.444.0357",
    journal = "PoS",
    volume = "ICRC2023",
    pages = "357",
    year = "2023"
}

@article{weyrauch2025muonnumberreconstructionicetop,
    author = "Weyrauch, Mark and others",
    collaboration = "IceCube",
    title = "{Muon number reconstruction with IceTop using a two-component lateral distribution function}",
    eprint = "2509.13002",
    archivePrefix = "arXiv",
    primaryClass = "astro-ph.HE",
    reportNumber = "PoS-ICRC2025-437",
    doi = "10.22323/1.501.0437",
    journal = "PoS",
    volume = "ICRC2025",
    pages = "437",
    year = "2025"
}

@article{pyras2025advancesreconstructingcosmicrayenergy,
    author = "Pyras, Lilly and others",
    collaboration = "IceCube",
    title = "{Advances in reconstructing the cosmic-ray energy spectrum with IceTop}",
    eprint = "2507.08691",
    archivePrefix = "arXiv",
    primaryClass = "astro-ph.HE",
    reportNumber = "PoS-ICRC2025-367",
    doi = "10.22323/1.501.0367",
    journal = "PoS",
    volume = "ICRC2025",
    pages = "367",
    year = "2025"
}

@article{Greisen:1960wc,
    author = "Greisen, K.",
    title = "{Cosmic ray showers}",
    doi = "10.1146/annurev.ns.10.120160.000431",
    journal = "Ann. Rev. Nucl. Part. Sci.",
    volume = "10",
    pages = "63--108",
    year = "1960"
}

@article{IceCube:2013ftu,
    author = "Aartsen, M. G. and others",
    collaboration = "IceCube",
    title = "{Measurement of the cosmic ray energy spectrum with IceTop-73}",
    eprint = "1307.3795",
    archivePrefix = "arXiv",
    primaryClass = "astro-ph.HE",
    doi = "10.1103/PhysRevD.88.042004",
    journal = "Phys. Rev. D",
    volume = "88",
    pages = "042004",
    year = "2013"
}

@techreport{Heck:1998vt,
    author = "Heck, D. and others",
    title = "{CORSIKA: A Monte Carlo code to simulate extensive air showers}",
    institution = "Karlsruhe Institute of Technology",
    year = "1998"
}

@article{Battistoni:2007zzb,
    author = "Battistoni, Giuseppe and others",
    editor = "Albrow, M. and Raja, R.",
    title = "{The FLUKA code: Description and benchmarking}",
    reportNumber = "SLAC-REPRINT-2007-184",
    doi = "10.1063/1.2720455",
    journal = "AIP Conf. Proc.",
    volume = "896",
    pages = "31--49",
    year = "2007"
}

@article{Weyrauch:2025hyw,
    author = "Weyrauch, Mark and others",
    collaboration = "IceCube",
    title = "{Event-by-event reconstruction of air-shower events with IceCube using a two component lateral distribution function}",
    journal = "Cent. Eur. Astro. Bull.",
    doi = "10.48550/arxiv.2506.11507",
    eprint = "2506.11507",
    archivePrefix = "arXiv",
    primaryClass = "astro-ph.HE",
    year = "2025"
}

@article{IceCube:2021ixw,
    author = "Verpoest, Stef and Soldin, Dennis and De Ridder, Sam and others",
    collaboration = "IceCube",
    title = "{Testing Hadronic Interaction Models with Cosmic Ray Measurements at the IceCube Neutrino Observatory}",
    eprint = "2107.09387",
    archivePrefix = "arXiv",
    primaryClass = "astro-ph.HE",
    reportNumber = "PoS-ICRC2021-357",
    doi = "10.22323/1.395.0357",
    journal = "PoS",
    volume = "ICRC2021",
    pages = "357",
    year = "2021"
}

@article{Aartsen_2016,
   title={Characterization of the atmospheric muon flux in IceCube},
   volume={78},
   ISSN={0927-6505},
   url={http://dx.doi.org/10.1016/j.astropartphys.2016.01.006},
   DOI={10.1016/j.astropartphys.2016.01.006},
   journal={Astropart. Phys.},
   publisher={Elsevier BV},
   author = "Aartsen, M. G. and others",
   collaboration = "IceCube",
   year={2016},
   pages={1–27} }

@article{draper2025investigationelectromagneticmuonicairshower,
    author = "Draper, Lincoln and Varsi, Fahim and Soldin, Dennis and others",
    collaboration = "IceCube",
    title = "{Investigation of Electromagnetic and Muonic Air-Shower Components using IceTop Simulations}",
    eprint = "2508.08478",
    archivePrefix = "arXiv",
    primaryClass = "astro-ph.HE",
    reportNumber = "PoS-ICRC2025-424",
    doi = "10.22323/1.501.0424",
    journal = "PoS",
    volume = "ICRC2025",
    pages = "424",
    year = "2025"
}

@article{2022icrc.confE.372R,
    author = "Rivera-Rangel, David and Arteaga-Vel{\'a}zquez, Juan Carlos and others",
    collaboration = "KASCADE-Grande",
    title = "{Lateral density distributions of muons and electrons in EAS from the KASCADE-Grande data for different zenith angle intervals}",
    doi = "10.22323/1.395.0372",
    journal = "PoS",
    volume = "ICRC2021",
    pages = "372",
    year = "2021"
}

@article{Soldin:2018vak,
    author = "Soldin, Dennis and others",
    editor = "Pattison, B. and Itow, Y. and Sako, T. and Menjo, H.",
    collaboration = "IceCube",
    title = "{Atmospheric Muons Measured with IceCube}",
    eprint = "1811.03651",
    archivePrefix = "arXiv",
    primaryClass = "astro-ph.HE",
    doi = "10.1051/epjconf/201920808007",
    journal = "EPJ Web Conf.",
    volume = "208",
    pages = "08007",
    year = "2019"
}

@article{lilly2026,
    author = "Pyras, Lilly and Soldin, Dennis and Riehn, Felix",
    title = "{Probing Hadronic Interaction Models with Hybrid Muon Observables in Air Showers}",
    journal = "PoS",
    volume = "ISVHECRI2026",
    year = "2026",
    pages = "049"
}

@article{Albrecht:2025kbb,
    author = "Albrecht, J. and others",
    title = "{Global tuning of hadronic interaction models with accelerator-based and astroparticle data}",
    eprint = "2508.21796",
    archivePrefix = "arXiv",
    primaryClass = "astro-ph.HE",
    reportNumber = "FERMILAB-PUB-26-0089-PPD",
    doi = "10.1038/s42254-025-00897-3",
    journal = "Nature Rev. Phys.",
    volume = "8",
    pages = "98--114",
    year = "2026"
}

\clearpage

\end{document}